%% file: Main_final.tex
\documentclass[%
 amsmath,amssymb,
 aps, physrev,
reprint,
superscriptaddress,
floatfix 
]{revtex4-2}

\input{packages_shortcut}

\begin{document}

\title{Correlated Excited States of Solid-State Spin Defects from Quantum Defect Embedding Theory with a Semistochastic Heat-Bath Configuration Interaction Solver}

\author{Shimin Zhang}
\email{szhang943@wisc.edu}
\affiliation{Department of Materials Science and Engineering, University of Wisconsin-Madison, 53706, USA}

\author{Dong-Rong Wu}
\affiliation{Department of Chemistry, University of Wisconsin-Madison, 53706, USA}

\author{Haejung Koh}
\affiliation{Department of Chemistry, University of Wisconsin-Madison, 53706, USA}
\author{Erik Alfredo Perez}
\affiliation{Department of Materials Science and Engineering, University of Wisconsin-Madison, 53706, USA}

\author{Matthew Otten}
\affiliation{Department of Chemistry, University of Wisconsin-Madison, 53706, USA}
\affiliation{Department of Physics, University of Wisconsin-Madison, 53706, USA}

\author{Yuan Ping}
\email{yping3@wisc.edu}
\affiliation{Department of Materials Science and Engineering, University of Wisconsin-Madison, 53706, USA}
\affiliation{Department of Physics, University of Wisconsin-Madison, 53706, USA}
\affiliation{Department of Chemistry, University of Wisconsin-Madison, 53706, USA}

\begin{abstract}
Predicting excited states of solid-state spin defects from first principles requires balancing strong local electron correlation with the dynamical dielectric screening of the host crystal---a major challenge for electronic-structure methods. Quantum defect embedding theory (QDET) addresses this by combining correlated wavefunction methods on a defect-centered active space with a GW description of the host crystal, but the systematic convergence of QDET excited states with respect to active-space construction has remained challenging due to its computational cost.

We employ semistochastic heat-bath configuration interaction (SHCI) as an efficient impurity solver for QDET, achieving near–full configuration interaction accuracy for active spaces far larger than previously accessible.
This enables a systematic comparison of construction strategies beyond conventional energy-based criteria, complemented by wavefunction overlap as a diagnostic for state correspondence and many-body wavefunction convergence.
Using the NV$^{-}$ and SiV$^{0}$ centers in diamond as testbeds, 
we find that within the range of finite active-space sizes tested, localization-only schemes can converge to an incorrect excitation-energy limit by omitting energetically relevant valence bands. Energy-window-based and hierarchical localization–valence-band strategies both recover the correct limit, but the hierarchical scheme yields a cleaner separation between defect-localized and delocalized host states and provides a physically motivated criterion for choosing the localization truncation point.
Finally, by incorporating Jahn–Teller distortion of the $^{3}E_u$ excited state, we compare absorption- and emission-based estimates of the zero-phonon line and our SHCI-QDET results
are consistent with
its assignment to the $^3E_u \to {}^3A_{2g}$ transition.
\end{abstract}

\maketitle

\section{Introduction}

Point defects in wide-band-gap semiconductors have emerged as promising platforms for solid-state quantum technologies, including quantum sensing, quantum communication, and spin–photon interfaces~\cite{galiRecentAdvancesInitio2023}. Optically addressable defects such as the nitrogen–vacancy (NV$^-$) and silicon–vacancy (SiV$^0$) centers in diamond exhibit long spin coherence times and well-defined optical transitions that enable applications ranging from nanoscale magnetometry to quantum networks~\cite{Galli2026perspective}. The performance of these quantum defects is governed by their excited-state electronic structure, which determines optical transition energies, spin-selective intersystem crossing pathways, and coupling to lattice vibrations. Developing predictive first-principles methods capable of accurately describing these excited states~\cite{v3fp-821b, Ping2021-ec} is therefore essential for both interpreting experiments and guiding the discovery of new quantum defects.

Accurate theoretical descriptions of defect excitations remain challenging because they involve the coexistence of strong local electron correlation and dynamical dielectric screening from the surrounding crystal. 
Standard density functional theory often struggles with the multireference character of open-shell defect states.
Time-dependent DFT (TDDFT) often fails for double excitations and strongly localized states~\cite{jinExcitedStateProperties2023}. Conversely, many-body perturbation theory GW approximation and solving Bethe-Salpeter equation (BSE) methods accurately capture  electron correlations of semiconductors through nonlocal self-energy with dynamically-screened Coulomb interactions~\cite{Ping2013-CSR} but do not explicitly treat strong configuration interaction within localized defect orbitals.
These challenges motivate embedding approaches that combine high-level many-body treatments for localized orbitals with an efficient and accurate description of the extended host crystal.

Quantum defect embedding theory (QDET) provides such a multiscale framework by combining a correlated wavefunction treatment within a defect-centered active space with a GW-level description of the crystalline environment~\cite{maQuantumEmbeddingTheory2021,chenAdvancesQuantumDefect2025}. Recent developments~\cite{chenAdvancesQuantumDefect2025} have further improved the theoretical foundations of QDET, including refined treatments of double-counting corrections, hybridization effects between the defect and the environment, and systematic analysis of impurity solvers and active-space construction strategies. 
Despite these advances, practical applications remain limited by the computational cost of solving the many-body impurity problem. The exponential scaling of conventional configuration-interaction solvers restricts the number of occupied and virtual orbitals that can be treated explicitly, making systematic active-space convergence difficult. Furthermore, convergence is typically evaluated through excitation energies alone, which may not capture changes in the underlying correlated many-body wavefunctions.

Building on the refined QDET formalism of Ref.~\cite{chenAdvancesQuantumDefect2025}, we focus here on the systematic convergence of QDET with respect to active-space construction, particularly the treatment of virtual orbitals. Previous QDET studies~\cite{chenAdvancesQuantumDefect2025} employed several impurity solvers, including multireference configuration interaction (MR-CISD), selected configuration-interaction methods, and auxiliary-field quantum Monte Carlo (AFQMC). Ref.~\cite{chenAdvancesQuantumDefect2025} also examined the effect of unoccupied orbitals; however, its principal active-space convergence studies were based on the minimum model augmented progressively by occupied valence-band states, while virtual-orbital contributions were assessed separately by adding selected groups of unoccupied states. Here, we employ semistochastic heat-bath configuration interaction (SHCI)~\cite{doi:10.1021/acs.jctc.6b00407,Holmes2017,sharmaSemistochasticHeatBathConfiguration2017,doi:10.1021/acs.jctc.7b00900,doi:10.1021/acs.jctc.7b01019,doi:10.1021/acs.jpca.8b01554,zhang2025random}, which adaptively selects the most important determinants and approaches full configuration interaction accuracy with a greatly reduced variational space. This efficiency enables us to treat localized occupied and virtual orbitals on equal footing during active-space construction, removing the previous practical restriction on the localized virtual-orbital sector.

By exploiting the larger and more flexible active spaces enabled by SHCI, we develop a hierarchical orbital-selection strategy that separates defect-localized orbitals from delocalized valence- and conduction-band states, providing a physically motivated route to systematic active-space convergence. Beyond conventional energy-based convergence analysis, we introduce wavefunction overlap to track the evolution of many-body states as the active space is expanded and to assess convergence of the underlying correlated wavefunctions. Using the NV$^-$ and SiV$^0$ centers in diamond as representative systems, we show that commonly used localization-based active-space expansions can converge to incorrect excitation-energy limits within the range of finite active-space sizes tested when energetically relevant delocalized bulk states are excluded.

The rest of this paper is organized as follows. Section~II introduces the theoretical framework, including quantum defect embedding theory, the SHCI solver, and the wavefunction assessment metrics used for state identification and convergence criteria. Section~III summarizes the computational details, and Section~IV presents results, including SHCI benchmarks, active space studies for NV$^{-}$, SiV$^{0}$, and the Jahn-Teller–distorted SiV$^{0}$ in diamond. Section~V concludes this work and provides outlook.

\begin{figure}[ht]
    \centering\includegraphics[width=0.9\linewidth]{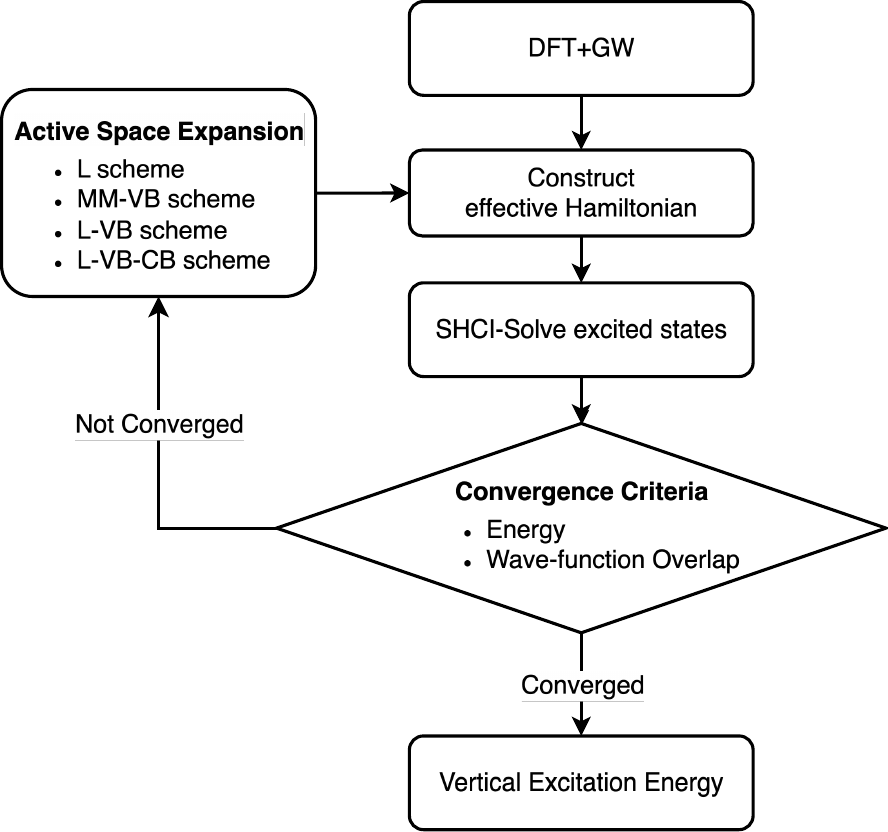}
    \caption{
    QDET workflow for excited-state calculations. A GW calculation of the defect supercell provides the screened Coulomb interaction $W^R$, which together with Kohn--Sham single-particle states defines an effective many-body Hamiltonian $H^{\mathrm{eff}}$ within a defect-centered active space. The active space is constructed using one of the schemes proposed in this work ($\Loc$, $\Evb$, $\LEvb$, or $\LEfull$); $H^{\mathrm{eff}}$ is then diagonalized by a selected CI solver in a Slater-determinant basis to yield correlated excited states with explicit multi-reference character. Convergence is determined from excitation energies and wavefunction-overlap diagnostics, and the active space is iteratively enlarged within the chosen scheme until both criteria are satisfied.
    }
    \label{fig:Workflow}
\end{figure}

\section{Theory}
\subsection{Quantum defect embedding theory}

Quantum defect embedding theory (QDET) provides a multiscale framework for treating a small set of strongly correlated, defect-centered orbitals embedded in a weakly correlated crystalline environment\cite{shengGreensFunctionFormulation2022,chenAdvancesQuantumDefect2025,bockstedteInitioDescriptionHighly2018}.  
The central object of QDET is the effective many-body Hamiltonian acting on the defect active space $A$.
The correlated electronic structure of the defect is obtained by diagonalizing the effective Hamiltonian
\begin{equation}
H^{\mathrm{eff}}
 = \sum_{ij \in A} t^{\mathrm{eff}}_{ij}\, a_i^\dagger a_j
 + \frac{1}{2} \sum_{ijkl \in A} v^{\mathrm{eff}}_{ijkl}\,
   a_i^\dagger a_j^\dagger a_l a_k ,
\label{eq:Heff}
\end{equation}
where $t^{\mathrm{eff}}$ contains the renormalized one-body terms.
The two-body term represents the interaction between
electrons within the reduced active space, and it can be constructed from environment-screened Coulomb kernel by
\begin{equation}
\begin{split}
    v^{\mathrm{eff}}_{ijkl}& \approx W^R_A(\omega=0)_{ijkl} \\
    &= \bra{ij}W^R\ket{kl} \text{ for } i,j,k,l \in A,
\end{split}
\end{equation}

where $W^R$ is the ``partially'' screened interaction obtained by removing polarization channels inside the active space. 
In practice, $W^R$ is evaluated within the constrained random-phase approximation (cRPA), following the Green’s-function formulation adopted in QDET~\cite{shengGreensFunctionFormulation2022,chenAdvancesQuantumDefect2025}. The resulting $W^R$ incorporates long-range dielectric screening from the crystal while excluding correlations that will later be treated explicitly by the many-body solver in the active space.

Because the low-level theory applied to the environment (DFT+$G_0W_0$) already includes part of the exchange and correlation, a double-counting (DC) term must be removed from the one-body contribution:
\begin{equation}
t^{\mathrm{eff}}_{ij}
    = (h_A)_{ij}
    + (\Sigma_A^{\mathrm{LOW}})_{ij}
    - (\Sigma^{\mathrm{DC}})_{ij}.
\end{equation}
Here $h(\mathbf{r})=-\tfrac{1}{2}\nabla^2+v^{\mathrm{ion}}(\mathbf{r})$ is the one-particle non-interacting Hamiltonian.

In this work, we adopt the refined exact double-counting (EDC) scheme introduced in Ref.~\cite{chenAdvancesQuantumDefect2025}. We emphasize that the effective Hamiltonian ultimately solved by SHCI is static: the two-body interaction is evaluated using the static limit $W_{\mathcal A}^{R}(\omega=0)$, while the frequency dependence enters the construction of the one-body double-counting term and is subsequently mapped onto a static, Hermitian effective one-body potential.
The double-counting term is defined by
requiring that the self-energy and irreducible polarizability computed from the effective Hamiltonian at low level of theory (GW) reproduce the corresponding quantities from the low-level theory when projected onto the active space, which result in the following relation: 
\begin{equation}
    \Sigma^{\mathrm{DC}} = \Sigma^{\mathrm{eff}}_{GW}, \quad P^{\mathrm{DC}} = P^{\mathrm{eff}}_{GW}
\end{equation}

\subsection{Semistochastic Heat-Bath Configuration Interaction}

Once $H^{\rm eff}$ is constructed, many-body eigenstates are obtained using configuration-interaction (CI) methods.  
Historically, full CI (FCI) has been used for small active spaces, but the factorial scaling limits its applicability.  
Recent works demonstrate that selected CI (including SHCI) retains FCI-level accuracy while enabling large active spaces that include both occupied and virtual defect-centered states~\cite{chenAdvancesQuantumDefect2025}.

The SHCI method~\cite{sharmaSemistochasticHeatBathConfiguration2017} is a selected configuration interaction approach that approximates eigenstates of the effective Hamiltonian $H^{\mathrm{eff}}$ by partitioning the determinant space into a variational subspace 
$\mathcal{V} = \{ \lvert D_1 \rangle, \ldots, \lvert D_n \rangle \}$ 
and a complementary perturbative subspace 
$\mathcal{P} = \{ \lvert D_{n+1} \rangle, \ldots, \lvert D_N \rangle \}$, 
typically initialized from single particle reference, e.g., Hartree--Fock state. Within the variational subspace, the wavefunction is expressed as
\begin{equation}
\ket{\Psi_{\mathcal{V}}} = \sum_{D_i \in \mathcal{V}} c_i \ket{D_i},
\label{eq:basic_eqn}
\end{equation}
and $\mathcal{V}$ is iteratively expanded by promoting determinants $D_a \in \mathcal{P}$ satisfying
\begin{equation}
\left| H^{\mathrm{eff}}_{ai} c_i \right| \ge \varepsilon_{\mathrm{var}}
\end{equation}
for at least one $D_i \in \mathcal{V}$~\cite{sharmaSemistochasticHeatBathConfiguration2017}. The updated coefficients $\{c_i\}$ are obtained by diagonalizing 
$H^{\mathrm{eff}}_{ij} = \langle D_i | H^{\mathrm{eff}} | D_j \rangle$ 
within $\mathcal{V}$ using the Davidson algorithm~\cite{DAVIDSON197587,DAVIDSON198949,MORGAN1992287}.

The remaining correlation energy is evaluated using second-order Epstein--Nesbet perturbation theory~\cite{PhysRev.28.695,10.1098/rspa.1955.0134}
\begin{equation}
\Delta E_2(\varepsilon_{\mathrm{pt}}) \approx
\sum_{D_a \in \mathcal{P}}
\frac{\left| \sum^{\varepsilon_{\mathrm{pt}}}_{D_i \in \mathcal{V}}
H^{\mathrm{eff}}_{ai} c_i \right|^2}
{E_0 - E_a},
\label{eqn:perturbative_correction}
\end{equation}
where $E_0$ is the eigenvalue of the corresponding state,
$E_a = \langle D_a | H^{\mathrm{eff}} | D_a \rangle$, and
$\sum^{\varepsilon_{\mathrm{pt}}}$ includes terms satisfying
$|H^{\mathrm{eff}}_{ai} c_i| \ge \varepsilon_{\mathrm{pt}}$. The formal limit is recovered as $\varepsilon_{\mathrm{pt}}$ approaches zero, but for small $\varepsilon_{\mathrm{pt}}$ storing all connected determinants becomes impractical. SHCI therefore evaluates $\Delta E_2$ semistochastically~\cite{sharmaSemistochasticHeatBathConfiguration2017}, separating deterministic and stochastic parts:
\begin{equation}
\Delta E_2(\varepsilon_{\mathrm{pt}})
=
\big[
\Delta E^{\mathrm{s}}_2(\varepsilon_{\mathrm{pt}})
-
\Delta E^{\mathrm{s}}_2(\varepsilon^{\mathrm{dtm}}_2)
\big]
+
\Delta E^{\mathrm{dtm}}_2(\varepsilon^{\mathrm{dtm}}_2),
\label{eq:shci_pt2_total}
\end{equation}
with $\varepsilon^{\mathrm{dtm}}_2 \ge \varepsilon_{\mathrm{pt}}$ the deterministic cutoff. In fast SHCI (FSHCI)~\cite{liFastSemistochasticHeatbath2018a}, the perturbative space is hierarchically partitioned with 
$\varepsilon^{\mathrm{dtm}}_2 > \varepsilon^{\mathrm{psto}}_2 > \varepsilon^{\mathrm{sto}}_2$ 
into deterministic, pseudo-stochastic, and stochastic components for improved efficiency. Further batch processing and implementation details are given in Ref.~\cite{liFastSemistochasticHeatbath2018a}.

For multiple electronic states, the same framework is applied within a shared variational space $\mathcal{V}$ from Eq.~(\ref{eq:basic_eqn}):
\begin{equation}
\ket{\psi_s} = \sum_{D_i \in \mathcal{V}} c_i^{(s)} \ket{D_i},
\label{eq:multistate_expansion}
\end{equation}
where $s$ labels any electronic state~\cite{Holmes2017}, corresponding to a state-averaged formulation. The space $\mathcal{V}$ is iteratively expanded by including determinants important to the targeted states. A determinant $D_j$ is added if
\begin{equation}
\left| H^{\mathrm{eff}}_{ji} \right|
\left(
\max_{s}
\left| c_i^{(s)} \right|
\right)
>
\varepsilon_{\mathrm{var}}
\label{eq:multistate_selection}
\end{equation}
for at least one $D_i \in \mathcal{V}$. This union-based selection ensures a balanced multistate description.

\subsection{Assessment of wavefunction}
When enlarging the active space in QDET, the many-body eigenstates obtained from different calculations must be matched in order to assess convergence. Because wavefunctions constructed in different active spaces belong to different Hilbert spaces, a consistent procedure is required to compare them.

We consider a small active space $A_S$ and an enlarged active space $A_L$,
\begin{equation}
\begin{aligned}
A_S &: \{\phi_1, \phi_2, \ldots, \phi_N\}, \\
A_L &: \{\phi_{o1}, \ldots, \phi_{om},\ \phi_1, \ldots, \phi_N,\ \phi_{u1}, \ldots, \phi_{ul}\},
\end{aligned}
\end{equation}
where $\{\phi_{oi}\}$ denote the added occupied orbitals and $\{\phi_{uj}\}$ denote the added virtual orbitals. The many-body eigenstates obtained from the effective Hamiltonians constructed for $A_S$ and $A_L$, respectively, are written as
\begin{equation}
\begin{aligned}
\ket{\Psi_n^{S}} &= \sum_i c_i^{S}\ket{\Phi_i^{S}}, \qquad \Phi_i^{S}\in D_S, \\
\ket{\Psi_m^{L}} &= \sum_j c_j^{L}\ket{\Phi_j^{L}}, \qquad \Phi_j^{L}\in D_L,
\end{aligned}
\end{equation}
where $D_S$ and $D_L$ are the Slater determinant spaces spanned by the orbitals in $A_S$ and $A_L$, respectively. Each Slater determinant is specified by its orbital occupation pattern.
\begin{equation}
\begin{aligned}
&\ket{\Phi_i^{S}} = \ket{f_1,f_2,...,f_N} \in D_S  \\
&\ket{\Phi_i^{L}} = \ket{f_{o1},...,f_{om}, f_1,...,f_N, f_{u1},...,f_{ul}} \in D_L  \\
\end{aligned}
\end{equation}
where $f_i=0,1$ is the occupation number of the orbital $i$. 
To compute overlaps between $\ket{\Psi_n^{S}}$ and $\ket{\Psi_m^{L}}$, we introduce an embedding map
\begin{equation}
\begin{aligned}
\ket{\Psi_n^{S}} \rightarrow &\ket{\tilde{\Psi}_n^{S}}
=
\ket{1_{o1},\ldots,1_{om}} \otimes \ket{\Psi_n^{S}} \otimes \ket{0_{u1},\ldots,0_{ul}}\\
&=
\sum_{i} c_i^{S}\ket{1_{o1},\ldots,1_{om}} \otimes\ket{\Phi^S_i}\otimes \ket{0_{u1},\ldots,0_{ul}}
\end{aligned}
\end{equation}
where for the effective Hamiltonian constructed in $A_S$, the expanded occupied orbitals are frozen with unit occupation and the expanded virtual orbitals are frozen as empty. The embedded wavefunction can be expressed as
\begin{equation}
\ket{\tilde{\Psi}_n^{S}} = \sum_i c_i^{S}\ket{\tilde{\Phi}_i^{S}}, \qquad \tilde{\Phi}_i^{S}\in D_L .
\end{equation}
Since all determinants in $D_L$ are constructed from a common orthonormal orbital basis, they form an orthonormal set. The wavefunction overlap is therefore
\begin{equation}
\begin{aligned}
O_{nm}
&= \langle \tilde{\Psi}_n^{S} | \Psi_m^{L} \rangle \\
&= \sum_{i,j} c_i^{S*} c_j^{L} \langle \tilde{\Phi}_i^{S} | \Phi_j^{L} \rangle
= \sum_{i,j} c_i^{S*} c_j^{L}\, \delta_{\tilde{\Phi}_i^{S},\Phi_j^{L}} .
\label{eq:Overlap}
\end{aligned}
\end{equation}
For a given reference state $\ket{\Psi_n^{S}}$, the enlarged-active-space states are ranked according to the overlap magnitude $|O_{nm}|$. The state $\ket{\Psi_m^{L}}$ with the largest overlap is identified as the corresponding state, since it has the largest projection onto the reference wavefunction and therefore the greatest many-body similarity according to the overlap criterion. This maximum overlap is used as a quantitative measure of wavefunction similarity across different active-space constructions.

For a $g$-fold degenerate reference manifold
$\{\Psi_{n_1}^{S},\ldots,\Psi_{n_g}^{S}\}$, individual eigenstates within the manifold are not uniquely defined. We first rank the enlarged-space states according to their total projection onto the reference manifold,
\begin{equation}
\tilde{O}_m
=
\left(
\sum_{i=1}^{g}
\left|O_{n_i m}\right|^2
\right)^{1/2},
\end{equation}
and use the state with the largest $\tilde{O}_m$ as an anchor. Its approximately energy-degenerate partners are then identified, and the overlap matrix between the reference and enlarged-space manifolds is analyzed by singular-value decomposition. The effective manifold overlap is defined as the root-mean-square singular value,
\begin{equation}
O_{\mathrm{eff}}
=
\left(
\frac{1}{g}
\sum_{k=1}^{g}\sigma_k^2
\right)^{1/2}.
\end{equation}
Details of the state-identification and degeneracy treatment are provided in the Supplemental Material~\cite{SI}.

Beyond state matching, the magnitude of the overlap provides a sensitive diagnostic of wavefunction convergence with respect to active-space expansion. If the many-body character of a state is already well captured in the smaller active space, the overlap remains large upon adding orbitals. In contrast, a substantial reduction in overlap indicates a qualitative change in the wavefunction, signaling missing correlation effects or state rotations induced by active-space enlargement.

\section{Computational Details}
The ground state properties were performed with the open source plane-wave code \textsc{Quantum ESPRESSO}~\cite{giannozziQUANTUMESPRESSOModular2009} with the PBE exchange-correlation functional~\cite{perdewGeneralizedGradientApproximation1996}, norm-conserving ONCV pseudopotentials~\cite{schlipfOptimizationAlgorithmGeneration2015,hamannOptimizedNormconservingVanderbilt2013}, and an 80~Ry plane-wave cutoff for wavefunctions. 
Ground-state geometries of NV$^{-}$ and SiV$^{0}$ in diamond were obtained from spin-polarized DFT in 215-atom cubic supercells with $\Gamma$-point sampling. 

QDET effective Hamiltonians were built from spin-constrained Kohn--Sham orbitals on the relaxed geometries, combined with a partially screened Coulomb interaction $W^R$ evaluated within the projective dielectric eigendecomposition (PDEP) framework in the \textsc{WEST}-code~\cite{wilsonIterativeCalculationsDielectric2009,yuGPUAccelerationLargeScale2022}, using $N_{\mathrm{PDEP}}=512$ eigenpotentials following Ref.~\cite{shengGreensFunctionFormulation2022}. Active spaces were constructed from selected Kohn--Sham orbitals using the $\Evb$, $\Loc$, $\LEvb$, and $\LEfull$ schemes defined in Sec.~\ref{sec:activespace}. Per-system orbital counts, localization thresholds, and energy window tests are reported in Supplemental Material~\cite{SI} Secs.~IV, VII, and~VIII.

The resulting Hamiltonians were diagonalized with the SHCI solver in the \textsc{Arrow} code~\cite{liFastSemistochasticHeatbath2018a,sharmaSemistochasticHeatBathConfiguration2017,yaoOrbitalOptimizationSelected2021}, using variational thresholds $\varepsilon_{\mathrm{var}}=1.0\times10^{-4}$ for NV$^{-}$ and $2.5\times10^{-5}$ for SiV$^{0}$, with $\varepsilon_{\mathrm{pt}}=10^{-3}\varepsilon_{\mathrm{var}}$. Convergence tests (Supplemental Material Sec.~II~\cite{SI}) show residual SHCI errors $\lesssim$1~meV for all reported excitation energies. The excited state structures of the $^3E_u$ and $^3A_{1u}$ states for SiV$^0$ were computed by real-time time-dependent DFT  with analytical forces as implemented in the \textsc{WEST}-code~\cite{jinExcitedStateProperties2023,yuGPUAccelerationLargeScale2022}. In the case of $^3E_u$, it captures the excited state low symmetry structure $C_{2h}$ due to Jahn-Teller effect. 

\section{Results}

\subsection{Benchmark of SHCI}
\begin{figure*}[ht]
    \centering
    \includegraphics[width=1\linewidth]{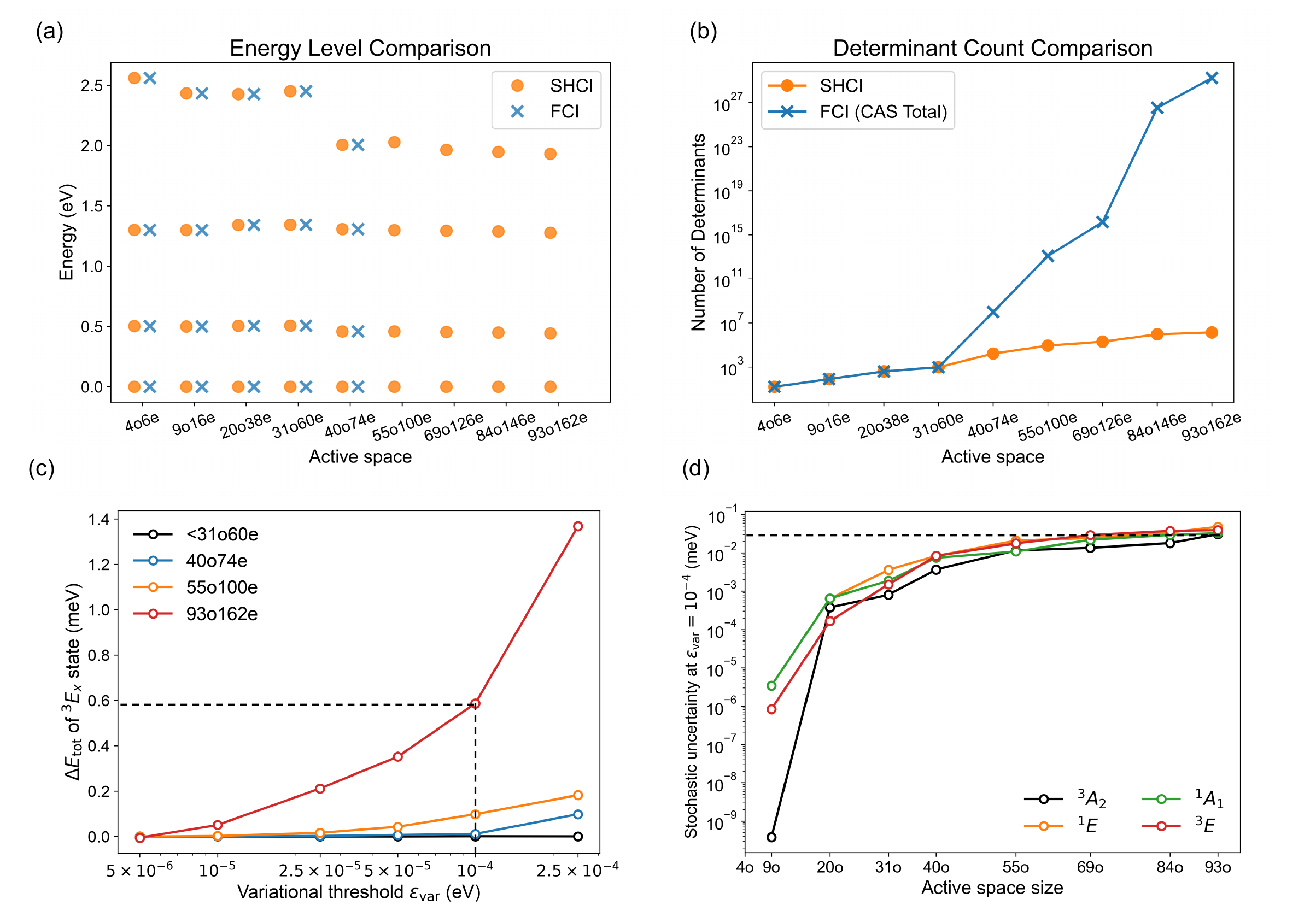}
    \caption{
    Benchmark and convergence of the SHCI solver for QDET calculations of the NV$^{-}$ center.
(a) QDET vertical excitation energies obtained using the full configuration interaction (FCI) solver in \textsc{PySCF}~\cite{pyscf_cite} and the semistochastic heat-bath configuration interaction (SHCI) solver in \textsc{Arrow}~\cite{liFastSemistochasticHeatbath2018a,sharmaSemistochasticHeatBathConfiguration2017,yaoOrbitalOptimizationSelected2021} for several low-lying states. Active spaces are labeled $(x)$o$(y)$e, with $x$ orbitals and $y$ electrons.
(b) Number of determinants diagonalized by each solver as a function of active-space size. The FCI solver spans the complete active space, with $N_{\mathrm{det}}^{\mathrm{CAS}}=\binom{N_o}{N_{e,\uparrow}}\binom{N_o}{N_{e,\downarrow}}$, whereas SHCI adaptively selects the most important determinants using a variational threshold $\varepsilon_{\mathrm{var}}=1\times10^{-4}$.
(c) Convergence of the $^3E$ excitation energy with respect to $\varepsilon_{\rm var}$ for representative active spaces, with $\varepsilon_{\rm pt}=10^{-3}\varepsilon_{\rm var}$. The energy difference is defined as $\Delta E_{\mathrm{tot}} = E_{\mathrm{SHCI}}(\varepsilon_{\mathrm{var}}) - E_{\mathrm{FCI}}^{\mathrm{ext}}$,
where $E_{\mathrm{SHCI}}(\varepsilon_{\mathrm{var}})$ is the SHCI excitation energy at a given variational threshold and $E_{\mathrm{FCI}}^{\mathrm{ext}}$ is the excitation energy extrapolated to the FCI limit (see Supplemental Material~\cite{SI} Sec.~II for details). 
The perturbative threshold is set proportional to the variational threshold as $\varepsilon_{\mathrm{pt}} = 10^{-3}\,\varepsilon_{\mathrm{var}}$. The dashed line represents the selected $\varepsilon_{\rm var}$ for NV$^-$.
(d) The semistochastic uncertainty of the SHCI energies for the low-lying states as a function of active-space size at $\varepsilon_{\mathrm{var}}=1\times10^{-4}$. The dashed line shows the saturated uncertainty at large active space size.
}
   
    \label{fig:SHCI_speed}
\end{figure*}

We benchmark the semistochastic heat-bath configuration interaction (SHCI) solver against FCI using the NV$^{-}$ center in diamond, considering a series of active spaces constructed by progressively adding orbitals with increasing localization on the defect.

Fig.~\ref{fig:SHCI_speed}(a) shows a direct comparison between the two methods for active spaces up to 40 orbitals (40o74e). In this regime, the vertical excitation energies (VEEs) computed with SHCI using a variational threshold of $1\times 10^{-4}$ agree with the FCI results within 0.5~meV. 
For a larger active space of 40 orbitals with 74 electrons (40o74e), the size of the full configuration space increases dramatically to approximately $9.7\times10^{7}$ determinants, whereas SHCI reduces the variational determinant space to only $1.6\times10^4$ determinants. This compression leads to a substantial reduction in computational cost and wall time. For this active space, the FCI calculation requires 31 hours using 128 CPU threads, whereas the corresponding SHCI calculation finishes in less than 10 minutes using 48 CPU threads. Active spaces beyond 40 orbitals are no longer tractable with the FCI solver employed in this work.

Fig.~\ref{fig:SHCI_speed}(b) compares the determinant counts used by the two solvers as a function of active-space size. While the determinant space of FCI grows factorially with active-space size, SHCI increases much more slowly by variationally selecting only the determinants that contribute most strongly to the many-body wavefunction. This slower growth in determinant count is the key factor that enables SHCI to access active spaces well beyond the practical limit of conventional FCI.

To quantify the residual SHCI error beyond the active spaces accessible to direct FCI, we extrapolate the SHCI total energies to the FCI limit using $x=-\Delta E_{\rm pt}$ and a quadratic fit, $E_{\rm tot}(x)=E_{\rm FCI}+a_1x+a_2x^2$ (Supplemental Material~\cite{SI} Sec.~II). 
Fig.~\ref{fig:SHCI_speed}(c) shows the deviation of the ${}^3E$ excited-state energy from the final extrapolated SHCI value, $\Delta E_{\mathrm{tot}}$, as a function of $\varepsilon_{\mathrm{var}}$. For all tested active spaces, the results exhibit a clear and systematic convergence toward the extrapolated limit as $\varepsilon_{\mathrm{var}}$ is reduced. We adopt production thresholds $\varepsilon_{\rm var}=1\times10^{-4}$ for NV$^{-}$ and $2.5\times10^{-5}$ for SiV$^{0}$, with $\varepsilon_{\rm pt}=10^{-3}\varepsilon_{\rm var}$. The state-resolved tests show deviations $\lesssim$1~meV from the extrapolated limit for all reported states, confirming that the common state-averaged determinant space of Eq.~(\ref{eq:multistate_selection}) provides a sufficiently balanced description of the targeted states. At fixed $\varepsilon_{\rm var}$, further decreasing $\varepsilon_{\rm pt}$ changes the reported excitation energies by less than 0.05~meV (Supplemental Material~\cite{SI} Sec.~II). Figure~\ref{fig:SHCI_speed}(d) shows that the statistical uncertainty of the semistochastic perturbative correction saturates at approximately $1\times10^{-2}$~meV for the larger active spaces. Detailed extrapolation and convergence data are provided in Supplemental Material~\cite{SI} Sec.~II.

In summary, SHCI retains near-FCI accuracy while reducing the determinant space by several orders of magnitude relative to FCI, allowing the active-space convergence studies considered below. 

\subsection{Active space selection scheme comparison}\label{sec:activespace}
\begin{figure*}[ht]
    \centering
    \includegraphics[width=1\linewidth]{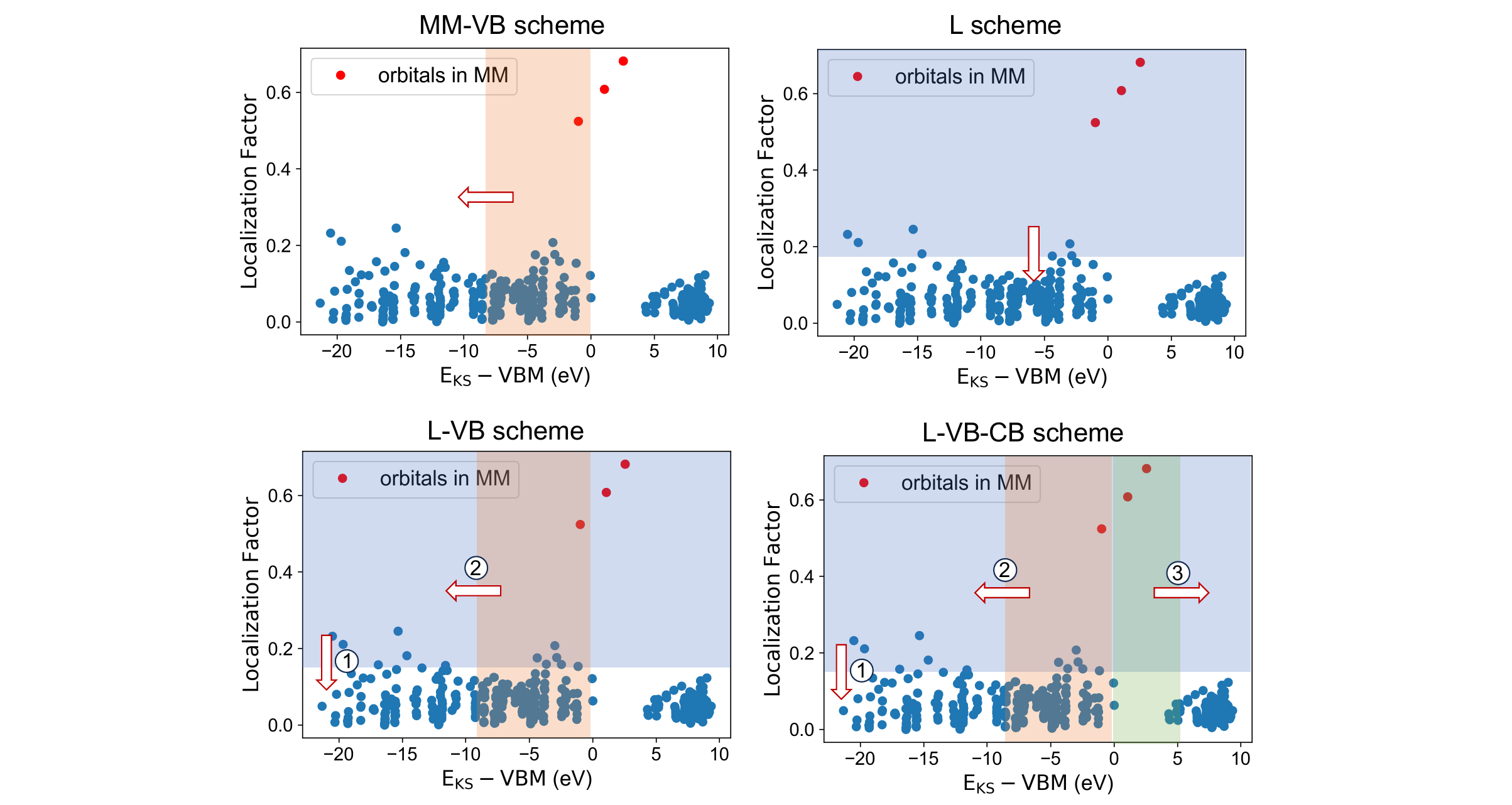}
    \caption{Active-space construction schemes illustrated for NV$^{-}$. Each point is a Kohn--Sham orbital plotted by its energy relative to the VBM and its localization factor, evaluated within a sphere of radius 5~Bohr centered on the defect. Red points mark orbitals of the minimum model (MM), the common starting point for all schemes. Shaded regions show the orbitals included in the active space at each stage, and arrows indicate the direction of expansion---enlarging the energy window or lowering the localization threshold. In $\LEvb$ and $\LEfull$, labels \circnum{1}--\circnum{2} and \circnum{1}--\circnum{3} mark successive expansion steps.
    }
    \label{fig:Scheme_plot}
\end{figure*}

The efficient SHCI solver enables systematic testing of active-space selection schemes. Prior QDET studies have relied on two main strategies. The first is a localization-based approach ($\Loc$ scheme) that selects orbitals with large real-space weight around the defect, with localization factor $\textsc{L}(\phi_i)= \int_{\Omega}|\phi_i(\mathbf{r})|^2\,d\mathbf{r}$~\cite{shengGreensFunctionFormulation2022}. The second is the minimum-model plus energy-window approach ($\Evb$ scheme)~\cite{maQuantumSimulationsMaterials2020,maFirstprinciplesStudiesStrongly2020,otisStronglyCorrelatedStates2025}, in which a symmetry-motivated minimum model is augmented by occupied Kohn–Sham orbitals within an energy window below the valence-band maximum. The $\Evb$ scheme typically yields smoother convergence of vertical excitation energies and reduced sensitivity to the localization radius~\cite{chenAdvancesQuantumDefect2025}, but both strategies generally omit virtual orbitals because of the steep scaling of conventional FCI solvers. This omission introduces defect-dependent errors: negligible for neutral group-IV vacancies, but $\sim$0.1 eV for NV$^{-}$~\cite{chenAdvancesQuantumDefect2025}.

With SHCI lifting this restriction, we systematically assess the role of virtual orbitals and evaluate several expansion schemes (Fig.~\ref{fig:Scheme_plot}). Beyond $\Loc$ and $\Evb$, we propose a hierarchical strategy, $\LEvb$ and $\LEfull$, that explicitly separates spatially localized defect orbitals, energetically nearby delocalized band states, and higher-lying virtual orbitals. The active space is first expanded under the $\Loc$ criterion and truncated once the wavefunction stabilizes, as judged by the wavefunction-overlap metric—restoring bonding combinations and deep-lying resonant defect orbitals essential for static correlation. It is then enlarged by sequentially adding delocalized valence-band ($\LEvb$) and conduction-band ($\LEfull$) states within energy windows relative to the band edges, incorporating long-range correlation from bulk states to refine excitation energies. 

At sufficiently small localization factors, $\textsc{L}$ becomes less effective for distinguishing among orbitals because many orbitals cluster within a narrow range of $\textsc{L}$. We define this poorly distinguishable regime as one containing more than 10 orbitals within $\Delta \textsc{L}=0.01$, which occurs around $\textsc{L}<0.1$ in Fig.~\ref{fig:Scheme_plot}. Orbitals within this regime are therefore treated collectively as delocalized for the purpose of active-space construction, even though their individual localization factors may still differ. Accordingly, wavefunction stabilization is identified by a smooth plateau in the wavefunction-overlap metric before entering this regime. 

In this work, the localization factor is evaluated within a sphere of radius 5 Bohr centered at the defect point-group center. In both localization and energy-window based expansion, the orbital expansion steps are selected around 10 orbitals per step. The near-degenerate orbitals or those with similar localization are added or removed as groups to avoid breaking symmetry-related sets. For the hierarchical schemes, the localization expansion is truncated at $\textsc{L}=0.12$ for NV$^{-}$ and $\textsc{L}=0.10$ for SiV$^{0}$, corresponding to active spaces of 40o74e for NV$^{-}$, 62o104e for SiV$^{0}$ at $D_{3d}$ symmetry, and 61o110e for SiV$^{0}$ at $C_{2h}$ symmetry. The subsequent valence-band expansion used to initialize the conduction-band expansion extends to 2.16, 1.65, and 1.67 eV below the VBM for NV$^{-}$, SiV$^{0}$ ($D_{3d}$), and SiV$^{0}$ ($C_{2h}$), respectively, yielding 60o114e, 71o122e, and 70o128e active spaces. Conduction-band orbitals are then added progressively above the CBM. The complete sequences of localization thresholds, energy windows, and corresponding electron and orbital counts are provided in Table~\ref{tab:AS_params}.

\begin{table*}[t]
\caption{Active-space construction parameters and stopping criteria.
Active spaces are labeled $(x)$o$(y)$e, with $x$ orbitals and $y$ electrons. The minimum model (MM) is the common
starting point of all schemes. The localization factor $\textsc{L}$ is evaluated in a
sphere of radius 5~Bohr centred on the defect point-group centre. In every stage,
near-degenerate orbitals and symmetry-related sets are added or removed together, in
steps of roughly 10 orbitals, and the perturbative SHCI threshold is
$\varepsilon_{\mathrm{pt}}=10^{-3}\varepsilon_{\mathrm{var}}$. Complete step-by-step
sequences are given in Supplemental Material~\cite{SI}  Figs.~S5, S13, and S15.}
\label{tab:AS_params}
\begin{ruledtabular}
\begin{tabular}{llll}
 & NV$^{-}$ & SiV$^{0}$ ($D_{3d}$) & SiV$^{0}$ ($C_{2h}$) \\
\hline
\multicolumn{4}{l}{\textit{Common}} \\
Minimum model                      & 4o6e & 9o16e & 9o16e \\
SHCI threshold $\varepsilon_{\mathrm{var}}$ & $1\times10^{-4}$ & $2.5\times10^{-5}$ & $2.5\times10^{-5}$ \\
\hline
\multicolumn{4}{l}{\textit{Localization stage} ($\Loc$; first stage of $\LEvb$ and $\LEfull$)\footnote{Stopping rule: plateau of the wavefunction overlap with the MM reference, reached before the regime in which more than 10 orbitals fall within $\Delta\textsc{L}=0.01$ ($\textsc{L}\lesssim0.1$).}} \\
Truncation threshold $\textsc{L}$  & 0.12   & 0.10   & 0.10 \\
Active space at truncation         & 40o74e  & 62o104e & 61o110e \\
\hline
\multicolumn{4}{l}{\textit{Valence-band stage} ($\Evb$, $\LEvb$)\footnote{Convergence criterion: change in vertical excitation energy below 50~meV over 2 consecutive steps and a stable overlap with the MM reference.}} \\
Window below VBM (eV)\footnote{Window at which the valence-band stage is truncated to start the conduction-band expansion.} & 2.16 & 1.65 & 1.67 \\
Active space at end of VB stage    & 60o114e  & 71o122e & 70o128e \\
Largest $\LEvb$ active space       & 100o194e & 115o210e & 114o216e \\
Largest $\Evb$ active space        & 92o182e  & 94o186e & -- \\
\hline
\multicolumn{4}{l}{\textit{Conduction-band stage} ($\LEfull$)} \\
Largest window above CBM (eV)      & 3.21 & 2.39 & 1.62 \\
Largest $\LEfull$ active space     & 117o114e & 104o122e & 91o128e \\
\hline
\multicolumn{4}{l}{\textit{Localization-only reference} ($\Loc$ continued past truncation)} \\
Largest $\Loc$ active space        & 93o162e & 114o188e & 100o172e \\
\end{tabular}
\end{ruledtabular}
\end{table*}

\subsubsection{NV$^{-}$ in diamond}

\begin{figure*}[ht]
    \centering
    \includegraphics[width=1\linewidth]{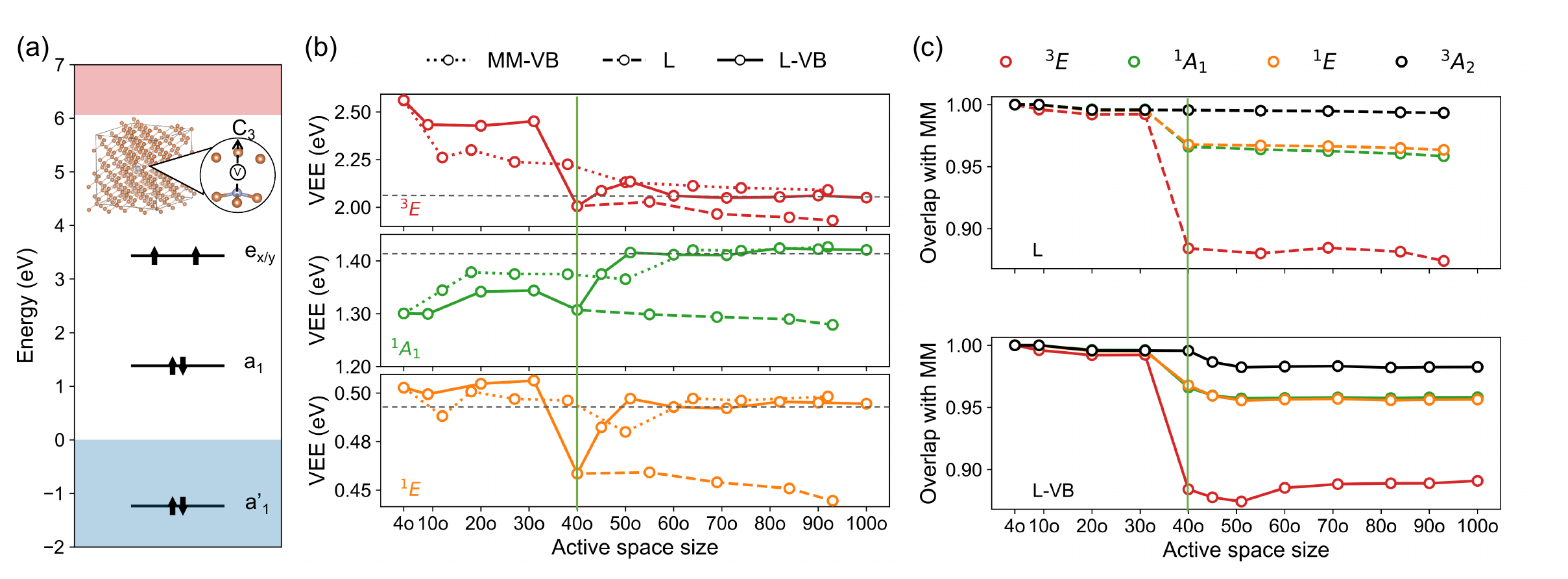}
    \caption{QDET active-space convergence for NV$^{-}$. (a) GW@PBE single-particle diagram of NV$^{-}$. (b) Vertical excitation energies of the $^3E$, $^1A_1$, and $^1E$ states (relative to the $^3A_2$ ground state) versus active-space size for the $\Loc$, $\Evb$, and $\LEvb$ schemes. (c) Wavefunction overlaps with the MM reference for $\Loc$ and $\LEvb$, with state correspondence fixed by maximizing the overlap; the $\Evb$ result is given in the Supplemental Material. The green vertical line marks the localization-stage truncation in $\LEvb$ ($L=0.12$).}
    \label{fig:NV_conv_compare}
\end{figure*}

We start with the NV$^{-}$ center in diamond, a prototypical benchmark system for solid-state spin defects. 
The NV$^{-}$ center consists of a substitutional nitrogen adjacent to a carbon vacancy in diamond~\cite{thieringInitioCalculationSpinorbit2017a,galiInitioTheoryNitrogenvacancy2019}. Its minimum model (MM), shown in Fig.~\ref{fig:NV_conv_compare}(a), comprises the defect-localized $a_1$, $e_x/e_y$, and deeper resonant $a_1'$ orbitals that define the minimal correlated subspace for the low-energy excitations.

Fig.~\ref{fig:NV_conv_compare}(b) compares the convergence of vertical excitation energies (VEEs) for the $\Evb$, $\Loc$, and $\LEvb$ schemes. The $\Evb$ and $\LEvb$ schemes converge to the same limit, while $\Loc$ converges to a significantly lower value—demonstrating that localization-only expansion omits energetically important valence-band states and yields an incorrect excitation-energy limit. Of the two converged schemes, $\LEvb$ offers a cleaner separation between defect-localized and host-derived correlation by first capturing the essential wavefunction reorganization on defect orbitals and then systematically incorporating delocalized valence-band states.

The wavefunction overlaps in Fig.~\ref{fig:NV_conv_compare}(c) clarify this behavior. Early in the $\Loc$ expansion, sharp drops in overlap signal qualitative changes in the correlated wavefunction as key defect-localized orbitals enter the active space. As the localization threshold is lowered further, the overlap reaches a plateau, indicating saturation of the localization stage. We truncate the localization stage at this point and continue the expansion with valence-band states in $\LEvb$, which converges in both energy and many-body wavefunction overlap at $\sim$60 orbitals.

\begin{figure}[ht]
    \centering
    \includegraphics[width=1\linewidth]{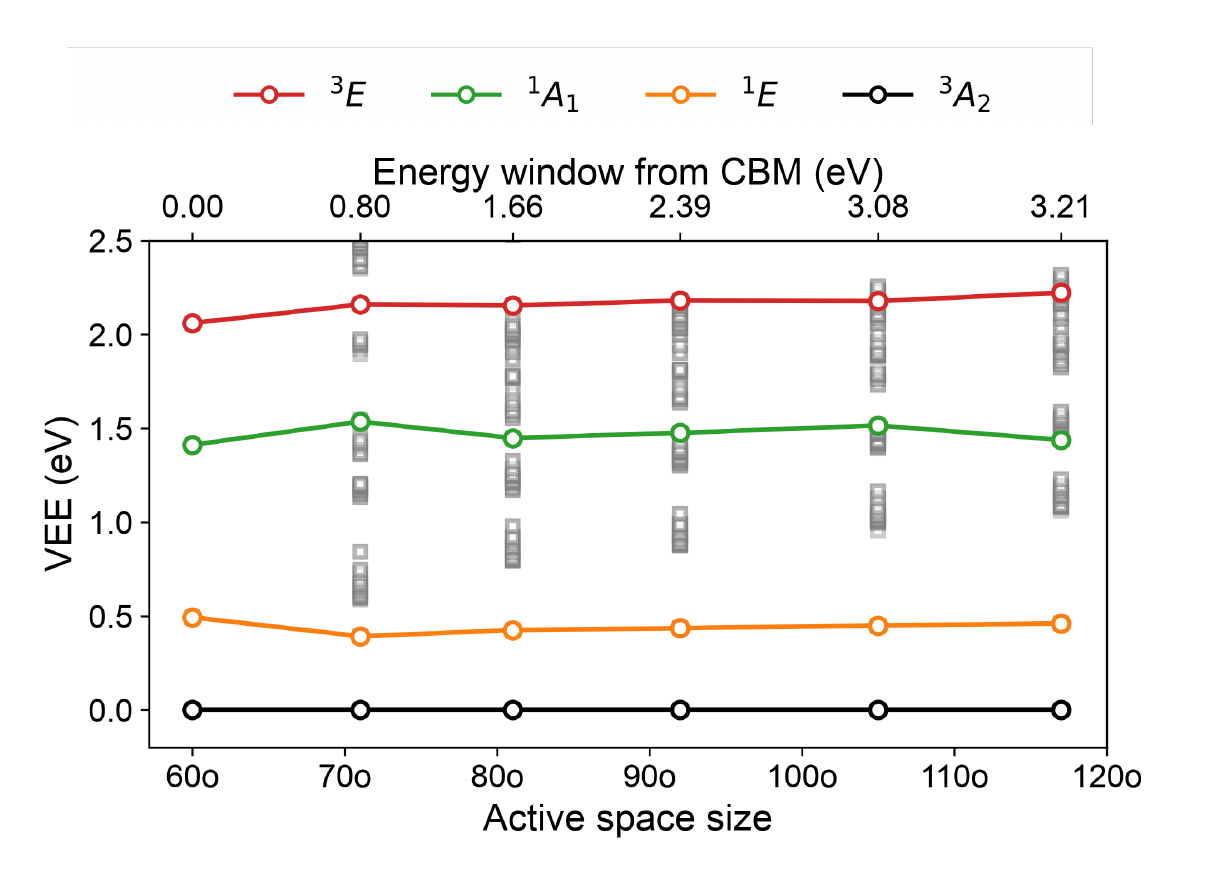}
    \caption{Effect of conduction-band expansion on NV$^{-}$ VEEs. Starting from the converged 60-orbital $\LEvb$ active space (valence-band window of 2.16~eV below the VBM), delocalized conduction-band orbitals are progressively included via an energy-window criterion (top axis: window measured from the CBM). Grey symbols mark defect-to-conduction-band ghost states.}
    \label{fig:NV-_CB_test}
\end{figure}

We next test the $\LEfull$ scheme by extending the converged 60-orbital $\LEvb$ space with delocalized conduction-band states. Since the defect-localized virtuals are already present, the added orbitals are predominantly host conduction-band states. As shown in Fig.~\ref{fig:NV-_CB_test}, these states introduce a dense manifold of low-lying defect-to-host charge-transfer excitations, identified here as ghost states. The one-particle reduced density matrix (1RDM) occupation analysis confirms this assignment (Supplemental Sec.~V and Figs.~S8--S9), where the representative ghost states consistently show depletion of a defect-localized orbital accompanied by population of a specific delocalized conduction-band orbital, with higher-energy ghost states involving higher conduction-band orbitals. No dominant valence-band-to-defect character is observed. For the targeted defect states, the $^3E$ state develops substantial $a_1\rightarrow$CB character in the 81-orbital $\LEfull$ space, accompanied by a reduction of its overlap with the minimum-model reference to $\sim0.7$, indicating appreciable mixing with these charge-transfer configurations. Their appearance coincides with reduced overlaps with the defect-localized references and increased static correlation, signaling strong mixing between defect excitations and charge-transfer states (diagnostics in Supplemental Material~\cite{SI} Figs. S8–S10). Concurrently, the defect-localized VEEs shift by up to $\sim$0.16~eV ($^3E$, Table~\ref{tab:NV_conv}); we attribute these shifts to this artificial mixing rather than to improved convergence of the targeted excitations. Notably, the $^1A_1$ shift seen at 81 orbitals largely relaxes as the conduction-band window is widened further, whereas the $^3E$ shift persists and grows (Fig.~\ref{fig:NV-_CB_test}), indicating that the two states couple differently to the artificial charge-transfer manifold.

As the conduction-band space is enlarged, the charge-transfer manifold shifts upward and away from the defect-localized excitations. The underlying defect-to-host charge-transfer channel is physical; we refer to these low-lying solutions as ghost states because the finite conduction-band representation places them substantially below the experimental NV$^{-}$ ionization energy of $\sim2.6$~eV~\cite{aslamPhotoinducedIonizationDynamics2013}. In the present calculation, the delocalized charge-transfer states are represented within a finite 215-atom supercell and a truncated conduction-band active space, where confinement and image-charge effects can contribute to their underestimated energies. Their artificially low energies enhance mixing with the targeted defect states. The charge-transfer analysis and ghost-state evolution are detailed in Supplemental Material~\cite{SI} Sec.~V.

We therefore expect this spurious mixing to diminish as the conduction-band space is further enlarged and the charge-transfer manifold approaches its physical energy range. Because this regime is not reached here, the present $\LEfull$ shifts should be interpreted as a measure of sensitivity to the artificially low-lying charge-transfer manifold rather than as a converged conduction-band correction. The sign of the fully converged correction cannot be established from the present calculations. Determining the physical conduction-band contribution will require larger supercells and a treatment in which the charge-transfer manifold is described on the same footing as the defect-localized excitations.

Taken together, $\LEvb$ is the most reliable active-space construction for NV$^{-}$ in the present QDET framework, with $\LEfull$ providing a measure of sensitivity to conduction-band contributions.
The corresponding excitation energies are summarized in Table~\ref{tab:NV_conv}.

\begin{table}[ht]
\centering
\caption{
Vertical excitation energies (VEEs, in eV) of the NV$^{-}$ center obtained with the $\Evb$, $\Loc$, $\LEvb$, and $\LEfull$ active-space construction schemes. Reported values are taken at the largest active space along each convergence curve in Fig.~\ref{fig:NV_conv_compare} and Fig.~\ref{fig:NV-_CB_test}, with sizes (orbitals/electrons) of 92/182, 93/162, 100/194, and 117/114, respectively. 
Experimental reference values are zero-phonon line (ZPL) energies extracted from photoluminescence measurements~\cite{1976NV1945peak}. To enable a more direct comparison with the calculated vertical excitation energies (VEEs), the corresponding Franck--Condon (FC) relaxation energy ($\sim 0.23$~eV) calculated from GW-BSE~\cite{NVcenterFC2010} is added to the ZPL to estimate the experimental VEE.
}

\label{tab:NV_conv}
\begin{tabular}{p{3.2cm} p{1.5cm} p{1.5cm} p{1.5cm} }
\hline\hline
\textbf{Scheme} & ${}^3E$ & ${}^1A_1$ & ${}^1E$ \\
\hline
$\Evb$               & 2.091 & 1.426 & 0.498 \\
$\Loc$                 & 1.932 & 1.279 & 0.445\\
$\LEvb$             & 2.050 & 1.420 & 0.494 \\
$\LEfull$ & 2.211 & 1.426 & 0.460 \\
Experiment (VEE)~\cite{NVcenterFC2010} & 2.18 & -- & -- \\
Experiment (ZPL)~\cite{1976NV1945peak}           & 
1.945  & 1.51--1.60 & 0.34--0.43 \\
\hline\hline
\end{tabular}
\end{table}

\begin{figure*}[ht]
    \centering
    \includegraphics[width=1\linewidth]{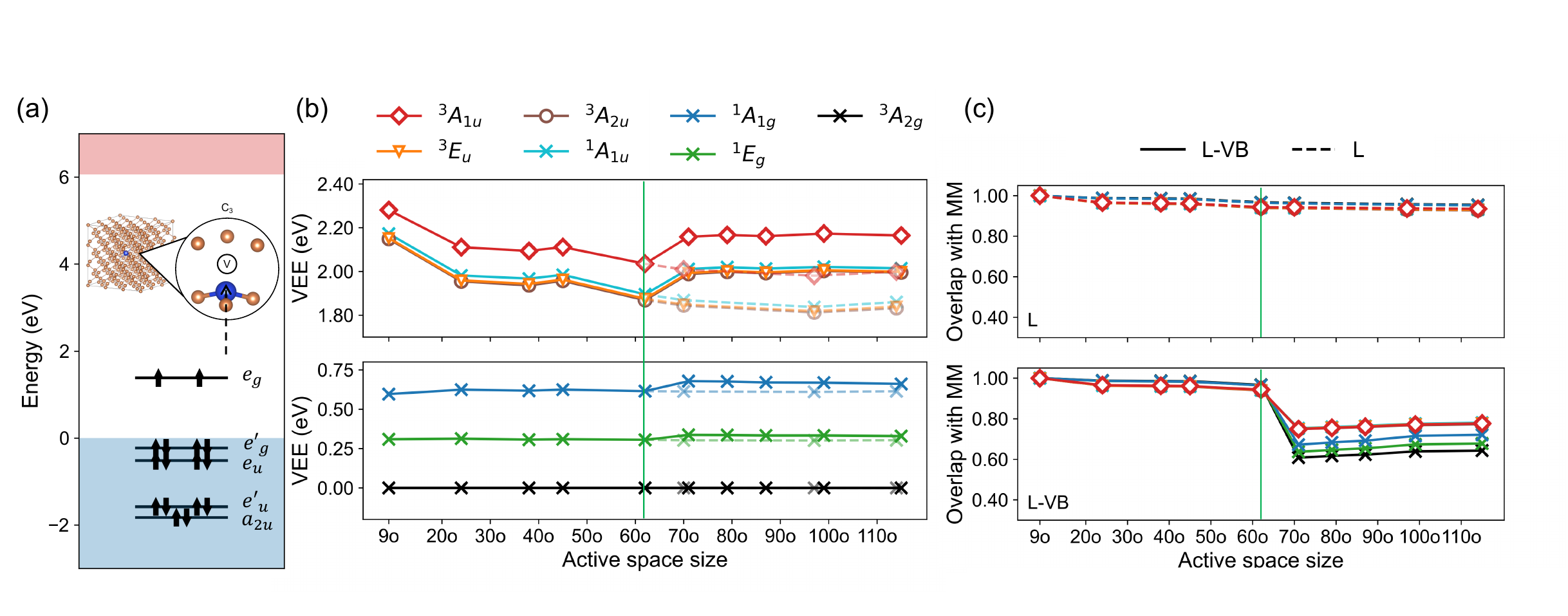}
   \caption{QDET active-space convergence for SiV$^{0}$ at $D_{3d}$ symmetry. (a) GW@PBE band structure of SiV$^{0}$. (b) QDET excitation energies versus active-space size for the $\LEvb$ scheme. The green vertical line marks the localization-stage truncation in $\LEvb$ ($L=0.1$). (c) Wavefunction overlaps with the MM reference for the $\Loc$ and $\LEvb$ schemes.}
    \label{fig:SiV0_D3d_SPC_Conv}
\end{figure*}
\subsubsection{SiV$^0$ defect in diamond}

\begin{figure}[ht]
    \centering
    \includegraphics[width=1\linewidth]{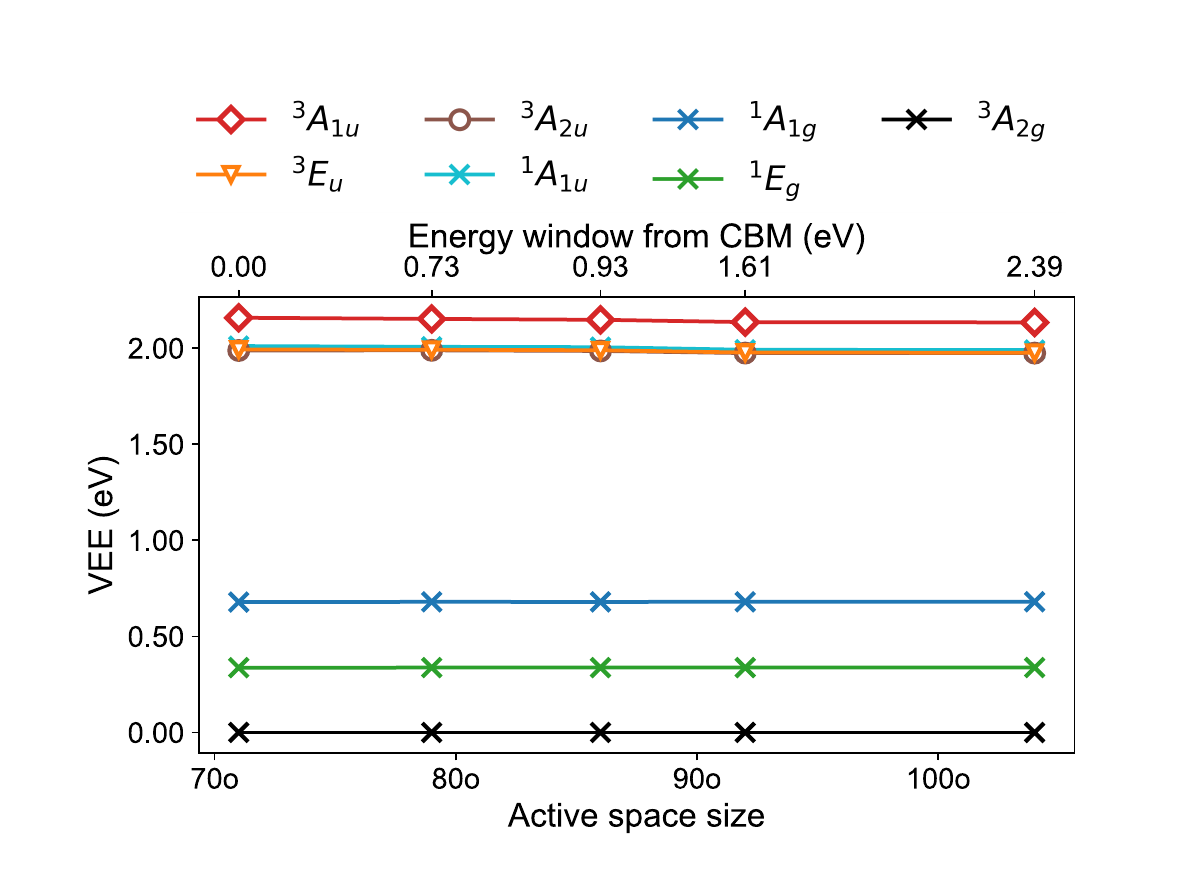}
    \caption{Effect of conduction-band expansion on SiV$^{0}$ VEEs at $D_{3d}$ symmetry. Starting from the converged 71-orbital $\LEvb$ active space (valence-band window of 1.65~eV below the VBM), delocalized conduction-band orbitals are progressively included via an energy-window criterion (top axis: window measured from the CBM).}
    \label{fig:SiV_CB_test}
\end{figure}

The neutral silicon-vacancy (SiV$^{0}$) center provides a useful contrast to NV$^{-}$ because its defect levels lie closer to the valence-band edge than to the conduction-band edge. As shown in Fig.~\ref{fig:SiV0_D3d_SPC_Conv}(a), SiV$^{0}$ adopts a split-vacancy geometry with $D_{3d}$ symmetry. Its minimum model (MM) consists of nine defect-centered orbitals: four doubly degenerate pairs ($e_g$, $e_u$, $e'_g$, $e'_u$) and a singly degenerate $a_{2u}$ state. This larger, more symmetric defect manifold complements NV$^{-}$ as a test case for how band-edge alignment governs active-space convergence.

Fig.~\ref{fig:SiV0_D3d_SPC_Conv}(b,c) shows the active-space convergence of VEEs and wavefunction overlaps for SiV$^{0}$. The hierarchy mirrors that of NV$^{-}$: the $\Loc$ scheme is insufficient, while $\Evb$ and $\LEvb$ converge to the same excitation-energy limit. The localization stage followed by the first few delocalized valence-band states again captures the largest qualitative changes in both energies and wavefunctions, after which convergence becomes smooth. Unlike NV$^{-}$, however, further inclusion of conduction-band states has little effect on the converged energies (Fig.~\ref{fig:SiV_CB_test}).

This contrast reflects the alignment of the defect levels with the host band edges. For NV$^{-}$, the relevant defect levels lie closer to the conduction-band edge, so adding delocalized conduction-band states introduces low-lying defect-to-host charge-transfer excitations that mix strongly with the targeted states. SiV$^{0}$, by contrast, is acceptor-like, with defect levels closer to the valence-band edge; correlation with delocalized valence-band states therefore dominates convergence, while conduction-band coupling remains weak.

The wavefunction diagnostics confirm this picture. Once $\LEvb$ is converged at 71 orbitals, further conduction-band expansion shifts all VEEs by $<$50~meV and introduces no low-lying ghost states between the defect-localized excitations. Adding the valence-band maximum, by contrast, induces a pronounced reorganization of the correlated wavefunctions despite only modest energy changes, indicating that the dominant remaining correlation arises from coupling to nearby valence-band states. Full convergence details and diagnostics are given in the Supplemental Material~\cite{SI}.

Taken together, the NV$^{-}$ and SiV$^{0}$ results show that the role of added host states in QDET is defect-dependent and set by the alignment of defect levels with the band edges: donor-like defects (NV$^{-}$) are most sensitive to conduction-band coupling, whereas acceptor-like defects (SiV$^{0}$) are governed by valence-band coupling.

\subsection{Jahn-Teller Effect on excited state properties of SiV$^0$}

The converged $D_{3d}$ vertical excitation energies are not directly comparable to the experimental zero-phonon line (ZPL) because the optically active excited state of SiV$^{0}$ undergoes strong Jahn–Teller relaxation. The low-lying $^{3}E_u$ manifold is Jahn–Teller active through its partially occupied $e_g$ and $e_u$ orbitals, forming $(e_g\otimes e_u)\otimes E_g$ that lowers the symmetry and stabilizes the excited state~\cite{thieringEgEuEg2019}. Including this distortion is therefore essential for a meaningful comparison with optical experiments.

\begin{figure*}[ht]
    \centering
    \includegraphics[width=1\linewidth]{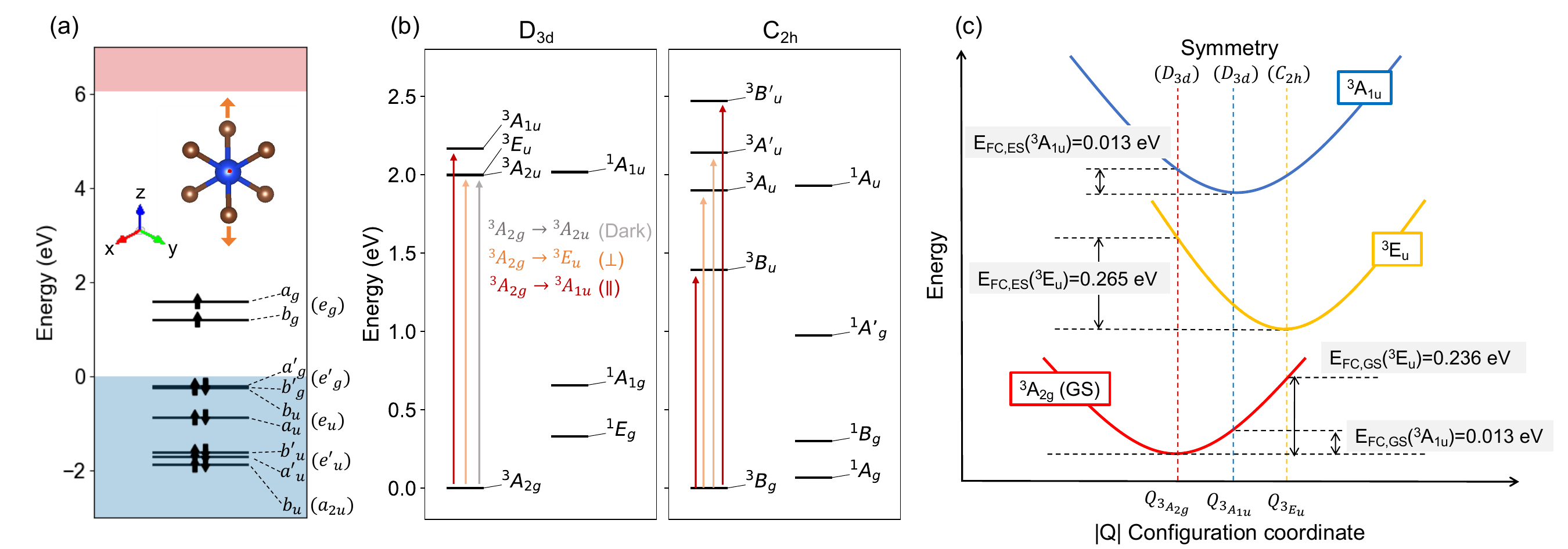}
    \caption{Jahn--Teller distortion and excited-state structure of SiV$^{0}$. (a) GW@PBE single-particle levels of SiV$^{0}$ in the Jahn--Teller-distorted $C_{2h}$ geometry, labeled by $C_{2h}$ irreducible representations with the parent $D_{3d}$ labels in parentheses. Inset: relaxed $C_{2h}$ structure; orange arrows mark the two elongated Si--C bonds. Si--C bond lengths are 1.988~\AA{} in the $D_{3d}$ ground state; at $C_{2h}$, two bonds elongate to 2.05~\AA{} and the other four contract to 1.965~\AA. (b) Converged QDET excitation energies at the $D_{3d}$ and $C_{2h}$ geometries. Red (orange) arrows indicate transitions allowed for light polarized parallel (perpendicular) to the defect axis; gray arrows denote dark transitions (selection-rule analysis in the Supplemental Material~\cite{SI}). (c) Configuration-coordinate diagram of the $^{3}A_{2g}$ ground state and the $^{3}E_u$ and $^{3}A_{1u}$ excited states, with Franck--Condon shifts ($E_{FC}$) from TDDFT~\cite{jinExcitedStateProperties2023}; the $D_{3d}\!\to\!C_{2h}$ symmetry lowering of $^{3}E_u$ highlights its Jahn--Teller character.
    }
    \label{fig:SiV0_C2h}
\end{figure*}

We evaluate the excited-state spectrum at the relaxed excited-state geometry from TDDFT~\cite{jinExcitedStateProperties2023}. As shown in Fig.~\ref{fig:SiV0_C2h}(a), relaxation lowers the symmetry from $D_{3d}$ to $C_{2h}$ and lifts the degeneracies of the $e_g$ and $e_u$ manifolds; the $^{3}E_u$ state correspondingly splits into nondegenerate $^{3}B_u$ and $^{3}A_u$ branches, with the lower $^{3}B_u$ component optically allowed and defining the lowest bright excitation. The resulting QDET excitation energies under the $\LEvb$ scheme are reported in Fig.~\ref{fig:SiV0_C2h}(b) for both geometries: at $C_{2h}$, the $^{3}B_g\to\,^{3}B_u$ transition is allowed for light polarization along the new $C_2$ axis and yields the lowest bright VEE of 1.445~eV.

Fig.~\ref{fig:SiV0_C2h}(c) summarizes the adiabatic picture and its relation to the observed ZPL. A fully multireference treatment of excited-state structural relaxation lies beyond the present framework, so we estimate the ZPL with two complementary expressions that combine QDET vertical excitation energies with Franck–Condon shifts from TDDFT~\cite{jinExcitedStateProperties2023}—an absorption-based estimate,
\begin{equation}
\mathrm{ZPL}^{\mathrm{abs}} = \mathrm{VEE}(^{3}A_{2g}) - E_{\mathrm{FC,ES}},
\end{equation}
and an emission-based estimate,
\begin{equation}
\mathrm{ZPL}^{\mathrm{emit}} = \mathrm{VEE}(^{3}E_u\,|\,^{3}A_{1u}) + E_{\mathrm{FC,GS}},
\end{equation}
where $E_{\mathrm{FC,GS}}$ and $E_{\mathrm{FC,ES}}$ are the Franck–Condon shifts of the ground and excited states.

Predicted ZPLs for the $^{3}E_u$ and $^{3}A_{1u}$ states are listed in Table~\ref{tab:SiV_ZPL_prediction}. Including Jahn–Teller distortion lowers the predicted $^{3}E_u$ ZPL relative to the fixed-symmetry $D_{3d}$ vertical excitation and improves agreement with experiment. 
While the predicted ZPLs ($1.681~\mathrm{eV}$ from emission and $1.733~\mathrm{eV}$ from absorption) remain quantitatively higher than the experimental $1.310~\mathrm{eV}$ line, the relative energy ordering of the $^3E_u$ and $^3A_{1u}$ states is consistent with assigning the $1.310~\mathrm{eV}$ line to the $^3E_u \to {}^3A_{2g}$ transition.
This suggests that the observed emission originates from a Jahn–Teller-stabilized $^3E_u$ state rather than a purely high-symmetry transition~\cite{greenElectronicStructureNeutral2019}. 
The slightly better agreement of $\mathrm{ZPL}^{\mathrm{emit}}$ is consistent with the higher reliability of ground-state—relative to excited-state—relaxation in the present mixed-level treatment. 
We attribute the residual $0.37\text{--}0.42~\mathrm{eV}$ overestimate primarily to vibronic renormalization of the electronic levels, which is known to be sizable in diamond defects~\cite{kunduQuantumVibronicEffects2024}. Further quantitative refinement of the ZPL could incorporate electron--phonon coupling directly at the multireference level, providing a consistent treatment of vibronic corrections to the QDET-SHCI excitation energies and Franck--Condon relaxation. Dynamic Jahn--Teller coupling could additionally account for nuclear quantum motion and vibronic mixing on the Jahn--Teller potential-energy surface, refining the vibronic level energies beyond the static relaxed geometry. Spin--orbit coupling could also be incorporated to resolve the fine structure of the $^3E_u$ manifold, although its effective splitting is only on the order of a few meV and is therefore not expected to appreciably affect the present ZPL discrepancy. These extensions provide a systematic route toward a fully vibronic, multireference description of the SiV$^0$ excited states.

\subsection{Formal Exact Limit of the Active-Space Expansion}
It is useful to distinguish the formal exact limit from the practical convergence reached at finite active-space sizes. The $\Loc$, $\LEvb$, and $\Evb$ schemes considered here represent different paths for systematically expanding the active space, but they share the same formal endpoint. When the active space \(\mathcal{A}\) is expanded to include the complete set of KS orbitals, the active-space polarizability approaches the total polarizability, \(P_0^A\to P_0\), and hence the residual environmental polarizability vanishes, \(P_0^R=P_0-P_0^A\to0\). Consequently, the partially screened interaction is restored to the bare Coulomb interaction, \(W^R\to v\), while the corresponding double-counting contribution is removed. The effective Hamiltonian therefore reduces to the bare electronic Hamiltonian of the full supercell, whose exact solution corresponds to the full-CI limit within the chosen single-particle basis. Thus, irrespective of the orbital-selection criterion, all three schemes converge to the same formal exact limit when all KS orbitals are included. The central question addressed in this work is therefore not which scheme defines a different limiting solution, but which active-space expansion provides the most efficient path toward this common limit. At finite active-space sizes, the degrees of freedom outside \(\mathcal{A}\) continue to provide environmental screening through \(W^R\); an efficient construction should retain this screening while progressively incorporating the correlation channels most relevant to the target excitations. From this perspective, the different schemes are distinguished by the rate at which they approach the common full-CI limit, rather than by the limit itself.

\begin{table}[htbp]
\centering
\caption{Vertical excitation energies (VEEs) and zero-phonon line (ZPL) estimates for low-lying excited states of SiV$^{0}$, in eV. State labels use $D_{3d}$ notation, with the corresponding $C_{2h}$ representations in parentheses. For the Jahn–Teller-active $^{3}E_u$ manifold, only the lower split component ($^{3}B_u$) is reported. ZPL$^{abs}$ and ZPL$^{emit}$ are the two estimators defined in the text. Franck–Condon shifts (TDDFT@PBE): $^{3}E_u$, $E_{\mathrm{FC,GS}}=0.236$, $E_{\mathrm{FC,ES}}=0.265$~\cite{jinExcitedStateProperties2023}; $^{3}A_{1u}$, $E_{\mathrm{FC,GS}}=E_{\mathrm{FC,ES}}=0.013$ (this work, same level of theory).}
\label{tab:SiV_ZPL_prediction}
\begin{tabular}{lcc}
\hline\hline
 & $^3E_u$ ($^3B_u$) & $^3A_{1u}$ ($^3A_u$) \\
\hline
VEE$^{abs}$ & 1.998 & 2.164 \\
VEE$^{emit}$ & 1.445 & 1.919 \\
ZPL$^{abs}$ & 1.733 & 2.151 \\
ZPL$^{emit}$ & 1.681 & 1.932 \\
ZPL (exp.)~\cite{dhaenens-johanssonOpticalPropertiesNeutral2011b,greenElectronicStructureNeutral2019} & 1.310 & -- \\
\hline\hline
\end{tabular}
\end{table}

\section{Conclusion}

Integrating SHCI into QDET enables near-FCI treatment of active spaces substantially larger than those accessible to conventional FCI, allowing systematic assessment of active-space convergence for correlated defect excited states.

Our active-space tests show that apparent convergence of excitation energies does not necessarily imply convergence of the correlated wavefunction. Wavefunction-overlap diagnostics reveal that localization-only expansion can converge to an incorrect limit, whereas $\Evb$ and $\LEvb$ recover the same excitation energies. The hierarchical $\LEvb$ scheme additionally separates localized and host-derived correlation, providing a physically motivated criterion for terminating the localization expansion. 

The comparison between NV$^{-}$ and SiV$^{0}$ further identifies band-edge alignment as a practical guide for active-space construction, where the dominant host-state contribution depends on whether the relevant defect levels couple most strongly to the valence or conduction bands. For SiV$^{0}$, incorporating Jahn–Teller relaxation lowers the $^{3}E_u$ excitation and is consistent with assigning the observed 1.310-eV ZPL to the $^3E_u \to {}^3A_{2g}$ transition. 
Together, these results provide practical criteria for constructing and assessing QDET active spaces and motivate future extensions to electron–phonon coupling, finite-temperature effects, and dynamical processes.

\section*{Data availability}

The simulation input files, example output files, source data, Python post-processing scripts, and QDET--SHCI interface code used in this study are publicly available in the Dryad repository
under DOI:
\href{https://doi.org/10.5061/dryad.98sf7m10t}{10.5061/dryad.98sf7m10t}.

\section*{Code availability}
The electronic-structure calculations were performed using the open-source software packages \textsc{Quantum ESPRESSO}~\cite{giannozziQUANTUMESPRESSOModular2009} and \textsc{WEST}~\cite{wilsonIterativeCalculationsDielectric2009,yuGPUAccelerationLargeScale2022}. The semistochastic heat-bath configuration interaction (SHCI) calculations were performed using the \textsc{Arrow} code~\cite{liFastSemistochasticHeatbath2018a,sharmaSemistochasticHeatBathConfiguration2017,yaoOrbitalOptimizationSelected2021}. 
The Python post-processing scripts and interface code used to construct the QDET effective Hamiltonian from WEST output, generate Arrow SHCI inputs, and compute many-body wavefunction overlaps are publicly available in the Dryad repository (\href{https://doi.org/10.5061/dryad.98sf7m10t}{DOI: 10.5061/dryad.98sf7m10t}).

\section*{Author contributions}
S. Zhang and D. Wu performed first-principles calculations of ground and excited state properties at QDET-SHCI. S.~Zhang led the data analysis and wrote the first draft of the manuscript. E. Perez performed the TDDFT calculations for excited-state forces. H. Koh helped examine and analyze SHCI calculations. M. Otten supervised and analyzed the SHCI calculations.  All authors contributed to the writing of the manuscript. Y. Ping designed and supervised the study.

\section*{Competing interests}

The authors declare no competing interests.

\section*{Additional information}

\textbf{Supplementary information} 
See Supplemental Material at [URL will be inserted by publisher] for additional computational details, convergence tests of the SHCI solver and active spaces, state identification and treatment of degenerate manifolds, ghost-state and wavefunction analyses, optical selection rules, and the frequency dependence of the QDET double-counting scheme.

\textbf{Correspondence} and requests for materials should be addressed to Y.P.

\section*{Acknowledgments}

We acknowledge helpful discussions and valuable insights from Siyuan Chen, Victor Yu, and Giulia Galli. Y.P., S.Z., and D.-R.W. acknowledge support from the National Science Foundation under Grant No.~DMR-2143233. E.A.P. acknowledges support from the AFOSR CFIRE program under Grant No.~FA9550-23-1-0418.
This research used resources of the National Energy Research Scientific Computing Center (NERSC), a U.S. Department of Energy Office of Science User Facility operated under Contract No. DE-AC02-05CH11231. This work used the TACC Stampede3 system at the University of Texas at Austin through allocation PHY240212 from the Advanced Cyberinfrastructure Coordination Ecosystem: Services and Support (ACCESS) program, which is supported by US National Science Foundation grants No. 2138259, No. 2138286, No. 2138307, No. 2137603, and No. 2138296.

\bibliographystyle{apsrev4-2}
\bibliography{Ref_paper}

\end{document}

%% file: packages_shortcut.tex
\usepackage{graphicx} 
\usepackage{url}
\usepackage{hyperref} 
\usepackage[dvipsnames]{xcolor} 
\usepackage{amsmath,amssymb}
\usepackage{svg} 
\usepackage{physics}
\usepackage{comment}
\usepackage{multirow}
\usepackage[normalem]{ulem}

\def\D3d{\text{D}_{\text{3d}}}
\def\C3v{\text{C}_{\text{3v}}}
\def\C2h{\text{C}_{\text{2h}}}

\newcommand{\Loc}{\textsc{L}}
\newcommand{\Evb}{\textsc{MM-VB}}

\newcommand{\LEvb}{\textsc{L-VB}}
\newcommand{\LEfull}{\textsc{L-VB-CB}}

\newcommand{\circnum}[1]{%
  \ensuremath{\raisebox{-0.15ex}{\textcircled{\scriptsize #1}}}%
}